\documentclass[11pt,letterpaper]{article}

\usepackage[letterpaper,
            top=1.25in,
            bottom=1.25in,
            left=1in,
            right=1in]{geometry}
\usepackage{setspace}
\usepackage{titlesec}
\titlespacing*{\paragraph}{0pt}{0.05\baselineskip}{0.5em}

\usepackage[utf8]{inputenc}
\usepackage[T1]{fontenc}
\usepackage{mathtools,amssymb,amsthm}

\IfFileExists{newpxtext.sty}{%
  \usepackage{cabin}
  \usepackage[theoremfont,tighter]{newpxtext}
  \usepackage[varbb,varg]{newpxmath}
  \usepackage[cal=euler,bb=dsserif,scr=boondoxo]{mathalpha}
}{%
  \usepackage{mathpazo}
  \usepackage[mathcal]{eucal}
  \usepackage{mathrsfs}
}

\usepackage{bm}
\usepackage{microtype}
\UseMicrotypeSet[protrusion]{basicmath}
\allowdisplaybreaks

\usepackage[dvipsnames]{xcolor}
\usepackage{cancel}
\usepackage{paralist}
\usepackage[shortlabels]{enumitem}
\setlist{nosep}
\setlist[itemize]{topsep=0.25\baselineskip}
\setlist[enumerate]{topsep=0.25\baselineskip}

\usepackage{graphicx,subcaption}
\usepackage[many]{tcolorbox}
\newtcolorbox{theoremframe}{
  enhanced, breakable, arc=2pt,
  colback=white, colframe=black!55, boxrule=0.45pt,
  boxsep=0pt, left=0.8em, right=0.8em, top=0.55em, bottom=0.55em,
  before skip=0.65\baselineskip, after skip=0.65\baselineskip
}
\usepackage{tikz}
\usetikzlibrary{3d,angles,arrows.meta,calc,patterns,quotes,shapes.misc,tikzmark}

\IfFileExists{algorithm.sty}{\usepackage{algorithm}}{}
\IfFileExists{algpseudocode.sty}{\usepackage{algpseudocode}}{}

\usepackage{tocloft}

\definecolor{refcol}{RGB}{36,123,160}
\definecolor{citecol}{RGB}{164,22,35}
\definecolor{defcol}{RGB}{10,105,75}

\usepackage{aliascnt}
\usepackage{hyperref}
\hypersetup{
  colorlinks=true,
  linkcolor=refcol,
  citecolor=citecol,
  urlcolor=blue!80!black,
  pdftitle={Exponential equidistribution of the permanent over finite fields of odd characteristic}
}
\newcommand{\newsharedtheorem}[2]{%
  \newaliascnt{#1}{theorem}%
  \newtheorem{#1}[#1]{#2}%
  \aliascntresetthe{#1}%
}

\theoremstyle{plain}

\newsharedtheorem{lemma}{Lemma}
\newsharedtheorem{corollary}{Corollary}
\newsharedtheorem{proposition}{Proposition}
\newsharedtheorem{claim}{Claim}
\newsharedtheorem{fact}{Fact}
\newsharedtheorem{observation}{Observation}
\newsharedtheorem{conjecture}{Conjecture}
\newsharedtheorem{question}{Question}
\newsharedtheorem{problem}{Problem}

\theoremstyle{definition}

\newsharedtheorem{definition}{Definition}
\newsharedtheorem{example}{Example}
\theoremstyle{remark}
\newsharedtheorem{remark}{Remark}

\theoremstyle{plain}

\usepackage[capitalize,nameinlink]{cleveref}

\crefname{claim}{Claim}{Claims}
\crefname{fact}{Fact}{Facts}
\crefname{observation}{Observation}{Observations}
\crefname{conjecture}{Conjecture}{Conjectures}
\crefname{question}{Question}{Questions}
\crefname{problem}{Problem}{Problems}
\crefname{stheorem}{Theorem}{Theorems}
\crefname{slemma}{Lemma}{Lemmas}
\crefname{sdefinition}{Definition}{Definitions}

\theoremstyle{plain}

\newtheorem{maintheorem}{}

\crefformat{maintheorem}{#2#1#3}
\Crefformat{maintheorem}{#2#1#3}

\crefformat{mainlemma}{#2#1#3}
\Crefformat{mainlemma}{#2#1#3}

\makeatletter
\newcommand{\mkcal}[1]{%
  \expandafter\providecommand\csname c#1\endcsname{\ensuremath{\bm{\mathcal{#1}}}}%
}
\@tfor\header@letter:=ABCDEFGHIJKLMNOPQRSTUVWXYZ\do{%
  \expandafter\mkcal\header@letter
}
\makeatother

\newcommand{\C}{\mathbb{C}}

\newcommand{\F}{\mathbb{F}}

\newcommand{\indicator}[1]{\mathbf{1}_{\left\{ #1\right\}}}

\newcommand{\defeq}{\coloneqq}

\newcommand{\seq}{\subseteq}

\renewcommand{\leq}{\leqslant}
\renewcommand{\le}{\leqslant}
\renewcommand{\geq}{\geqslant}
\renewcommand{\ge}{\geqslant}

\DeclarePairedDelimiter{\abs}{\lvert}{\rvert}
\DeclarePairedDelimiter{\card}{\lvert}{\rvert}
\DeclarePairedDelimiter{\norm}{\lVert}{\rVert}

\DeclareMathOperator*{\E}{\mathbb{E}}

\newcommand{\U}{\mathrm{U}}
\newcommand{\M}{\mathrm{M}}

\DeclarePairedDelimiterX{\cPr}[2]{[}{]}{#1 \;\delimsize|\; \begin{array}{@{}l@{}} #2 \end{array}}

\DeclareMathOperator{\per}{per}
\DeclareMathOperator{\perk}{perk}
\DeclareMathOperator{\dder}{D}

\DeclareMathOperator{\codim}{codim}

\DeclareMathOperator{\Tr}{Tr}

\let\tp=\transpose
\makeatletter
\let\restate@found\relax
\let\restate@foundnum\relax
\newcount\restate@count

\def\restate@hooklabel{\@ifnextchar[\restate@hooklabel@opt\restate@hooklabel@plain}
\def\restate@hooklabel@opt[#1]#2{\restate@record{#2}\restate@reallabel[#1]{#2}}
\def\restate@hooklabel@plain#1{\restate@record{#1}\restate@reallabel{#1}}
\def\restate@record#1{%
  \ifx\@currentHref\restate@thmanchor
    \xdef\restate@found{#1}%
    \global\let\restate@foundnum\restate@thisnum
  \fi}

\newcommand{\restate@typeset}[3]{%
  \edef\restate@eqstart{\number\value{equation}}%
  \let\restate@outerfound\restate@found
  \let\restate@outerfoundnum\restate@foundnum
  \global\let\restate@found\relax
  \IfValueTF{#2}{\begin{restate@orig@#1}[#2]}{\begin{restate@orig@#1}}%
    \let\restate@thmanchor\@currentHref
    \protected@edef\restate@thisnum{\csname the#1\endcsname}%
    \ifx\label\restate@hooklabel\else\let\restate@reallabel\label\fi
    \let\label\restate@hooklabel
    #3%
  \end{restate@orig@#1}%
  \ifx\restate@found\relax\else
    \expandafter\restate@store\expandafter{\restate@found}{#1}{#2}{#3}%
  \fi
  \global\let\restate@found\restate@outerfound
  \global\let\restate@foundnum\restate@outerfoundnum}

\newcommand{\restate@store}[4]{%
  \expandafter\gdef\csname restate@env@#1\endcsname{#2}%
  \expandafter\global\expandafter\let\csname restate@num@#1\endcsname\restate@foundnum
  \IfValueTF{#3}%
    {\expandafter\xdef\csname restate@note@#1\endcsname{\unexpanded{#3}}}%
    {\expandafter\global\expandafter\let\csname restate@note@#1\endcsname\relax}%
  \expandafter\xdef\csname restate@body@#1\endcsname{\unexpanded{#4}}%
  \expandafter\global\expandafter\let\csname restate@eqstart@#1\endcsname\restate@eqstart
  \expandafter\protected@xdef\csname restate@section@#1\endcsname{\thesection}%
  \expandafter\protected@xdef\csname restate@subsection@#1\endcsname{\thesubsection}}

\newcommand{\MakeRestatable}[1]{%
  \expandafter\let\csname restate@orig@#1\expandafter\endcsname\csname #1\endcsname
  \expandafter\let\csname endrestate@orig@#1\expandafter\endcsname\csname end#1\endcsname
  \RenewDocumentEnvironment{#1}{o +b}{\restate@typeset{#1}{##1}{##2}}{}}

\def\restate@gobblelabel{\@ifnextchar[\restate@gobblelabel@opt\@gobble}
\def\restate@gobblelabel@opt[#1]#2{}
\NewDocumentCommand{\restate@link}{m m}{\hyperref[#1]{#2}}

\NewDocumentCommand{\restate}{o m}{%
  \@ifundefined{restate@body@#2}%
    {\PackageError{header}{No restatable statement labelled `#2'}%
       {\string\restate\space only works after the original statement,
        and the label must belong to the statement itself.}}%
    {\begingroup
       \global\advance\restate@count\@ne
       \edef\restate@envname{\csname restate@env@#2\endcsname}%
       \edef\restate@saved{\the\value{\restate@envname}}%
       \expandafter\protected@edef\csname the\restate@envname\endcsname
         {\protect\restate@link{#2}{\csname restate@num@#2\endcsname}~Restated}%
       \expandafter\edef\csname theH\restate@envname\endcsname
         {restated.\the\restate@count}%
       \edef\restate@savedeq{\number\value{equation}}%
       \setcounter{equation}{\csname restate@eqstart@#2\endcsname}%
       \def\thesection{\csname restate@section@#2\endcsname}%
       \def\thesubsection{\csname restate@subsection@#2\endcsname}%
       \def\theHequation{restated.\the\restate@count.\arabic{equation}}%
       \let\label\restate@gobblelabel
       \let\label@in@display\restate@gobblelabel
       \IfValueTF{#1}%
         {\begin{restate@orig@\restate@envname}[#1]}%
         {\expandafter\ifx\csname restate@note@#2\endcsname\relax
            \begin{restate@orig@\restate@envname}%
          \else
            \begin{restate@orig@\restate@envname}[\csname restate@note@#2\endcsname]%
          \fi}%
       \csname restate@body@#2\endcsname
       \end{restate@orig@\restate@envname}%
       \setcounter{\restate@envname}{\restate@saved}%
       \setcounter{equation}{\restate@savedeq}%
     \endgroup}}

\@for\restate@env:=theorem,lemma,corollary,proposition,claim,fact,%
    observation,conjecture,question,problem,stheorem,slemma,sdefinition,%
    definition,example,remark,maintheorem,mainlemma\do{%
  \expandafter\MakeRestatable\expandafter{\restate@env}}
\makeatother

\title{\vspace{-1.5em}Exponential Equidistribution of the Permanent\\ in Odd Characteristic}
\author {
  Mohammad Mahdi Khodabandeh\\
  \texttt{mmk25@sfu.ca}\\
  Simon Fraser University
  \and
  Igor Shinkar\\
  \texttt{ishinkar@sfu.ca}\\
  Simon Fraser University
}
\date {\today}
\begin{document}
\maketitle
\vspace{-3.5em}

\begin{abstract}
Let $\mathbb{F}_q$ be a finite field of odd characteristic, and let $M$ be a uniformly random $n\times n$ matrix over $\mathbb{F}_q$. We show that there exists an absolute constant $C>0$ such that
\[
  \Pr[\text{permanent of } M \text{ is zero}] \leq \frac{1}{q} + C\big(\frac{1}{\sqrt q} + \frac{1}{2q}\big)^n.
\]
\end{abstract}

\section{Introduction}

The \emph{permanent} of a square $n\times n$ matrix $M = [a_{ij}]$ is
\[
\per(M) \defeq \sum_{\sigma \in S_n} \prod_{i = 1}^n a_{i\sigma(i)}.
\]

Let the entries of $M$ be sampled uniformly and independently from a finite field $\F_q$ of odd characteristic. What is the probability that $\per(M)=0$?
This probability determines the entire distribution of the permanent as permanent takes every nonzero value equally often. This question has been around for some time \cite{Kopparty2017, GGK}. It was explicitly conjectured by Ghasemi, Gross, and Kopparty~\cite{GGK} that $\Pr[\per(M) = 0] = 1/q + o(1)$. Recently, Sun, Yang, and Zeng~\cite{SYZ} proved the conjecture with $\Pr[\per(M) = 0]\le 1/q + O(\log(n)/n)$. We prove the following stronger result, with exponentially small distance term.

\begin{theoremframe}
\begin{maintheorem}\label{thm:main}
Let $q$ be an odd prime power and let $M\sim \M_{n\times n}$ be a uniformly random matrix with entries from $\F_q$. There is an absolute constant $C>0$ such that
\[
  \Pr[\per(M)=0] \leq \frac{1}{q} + C\big(\frac{1}{\sqrt q} + \frac{1}{2q}\big)^n.
\]
\end{maintheorem}
\end{theoremframe}

The bound in the theorem can be written as $\Pr[\per(M)=0] \leq \frac{1}{q} + Cq^{-cn}$ for $c = \frac{1}{2}-\frac{1}{2\sqrt{q}\ln(q)}$.
This bound is almost tight, up to the constant $c$ in the exponent, as for a random matrix $M$ it holds that $\Pr[\per(M) = 0] \ge \frac{1}{q} + \Omega(\frac{1}{q^n})$.
Indeed, denoting by $Z$ the event that the first row of $M$ is all zeros,
it is easy to see that when $Z$ happens, then $\per(M) = 0$,
and $\Pr[\per(M) = 0 \mid \neg Z] \geq 1/q$. Therefore,
$\Pr[\per(M) = 0] \ge \Pr[Z] + (1/q)(1-\Pr[Z]) = 1/q + (1-1/q)\Pr[Z] = \frac{1}{q} + \frac{1-1/q}{q^n}$.
It would be interesting to understand the correct constant $c$ in the exponent for different choices of $q$.

The corresponding question for the
determinant has a simple answer. Its probability of
vanishing tends to $1-\prod_{j\geq 1}(1-q^{-j})$; that is,
\[
\Pr[\det(M) = 0] = \frac{1}{q} + \Theta\big(\frac{1}{q^2}\big).
\]
In characteristic two the permanent and the determinant are the same, so the distribution of the permanent is known exactly.

\subsection{Previous work}

An early motivation for comparing these distributions came from
P\'olya's permanent problem. A bijection $\Phi$ on $n\times n$ matrices
satisfying $\per(A)=\det(\Phi(A))$ would, in particular, give a bijection
between the zero sets of the two functions. Dolinar, Guterman, Kuzma,
and Orel~\cite{dolinar2011polya} showed that for each $n\geq 3$ and all
sufficiently large odd $q$, fewer matrices have zero permanent than zero
determinant.

Part of the original motivation, as explained by Ghasemi, Gross, and Kopparty~\cite{GGK}, was to find a separation between the distributions of the
permanent and determinant akin to the computational separation
formulated in the $\mathrm{VP}$ vs $\mathrm{VNP}$ problem. As part of a recent wave of LLM-discovered proofs of long-standing open problems, Anthropic~\cite{ClaudeVPVNP} and OpenAI~\cite{OpenAIVPVNP} have recently announced proofs of $\mathrm{VP}\neq\mathrm{VNP}$, showing in particular that, over fields of characteristic other than~$2$, the permanent has no polynomial-size arithmetic circuits, let alone a polynomial-size determinantal representation. Nonetheless, the behavior of these polynomials on random matrices is of independent interest.

The question of how frequently the permanent of a random square matrix over $\F_3$ vanishes  appears as an open problem posed by Kopparty in the report of a 2017 Oberwolfach workshop~\cite{Kopparty2017}.
Scheinerman~\cite{Scheinerman} developed an efficient implementation of Ryser's formula to obtain the exact counts for $n\leq 5$ and estimated the zero probability up to $n=30$. For example, the estimation for $n=30$ is $\Pr_{M \sim \F_3^{30 \times 30}}[\per(M) = 0]\approx 0.33308$ which suggests that probability tends to $1/3$. Motivated by this, Scheinerman conjectured that the distribution of permanent over $\F_3$ approaches uniform.

Ghasemi, Gross, and Kopparty~\cite{GGK} conjectured that the distribution of the permanent of random $n\times n$ matrices approaches the uniform distribution on $\F_q$ as $n$ tends to infinity.
\begin{conjecture}[\cite{GGK}]\label{conj:GGK}
   Let $M \sim \M_{n\times n}$  be a uniformly random matrix with entries from a finite field $\F_q$ with $q$ being an odd prime power. Then
   \[
   \Pr[\per(M) = 0] = \frac{1}{q} + o(1).
   \]
\end{conjecture}

As they point out, the conjecture can be restated in terms of the maximal permanental minors of a random rectangular matrix. If $B$ consists of the first $n-1$ columns of $M$,
then expansion along the last column gives
\begin{equation}\label{eq:the-alpha-equality}
  \Pr[\per(M)=0]
  = \frac1q + \big(1-\frac1q\big)
    \Pr[\text{all $(n-1) \times (n-1)$ submatrices of $B$ have zero permanent}].
\end{equation}
\cite{GGK} showed a closely related result, namely that for a uniform $n\times m$ matrix with $m = O(\sqrt{n})$ the probability that all its $m \times m$ submatrices have zero permanent is $m q^{-n}+O(q^{-1.1n})$.
The leading term $m q^{-n}$ comes from matrices with a
zero column, and the most technical part of the proof is showing
that almost all the probability mass of the event that
all $m \times m$ submatrices have zero permanent comes from the probability
that one of the columns is all zero. A key ingredient in their proof is a characterization of \emph{jointly permanull spaces} of codimension one, a notion which they introduce. The subspaces $S_1,\dots,S_n\le \F_q^n$ are called jointly permanull if any matrix whose $j$-th column belongs to $S_j$ has zero permanent. They show that the only jointly permanull spaces of codimension $1$ are the trivial ones, namely those for which some coordinate is identically zero on all the subspaces.

Hunter, Kwan, and Sauermann~\cite{HKS} proved that for every fixed odd
$q$, the gap between the zero probabilities of the determinant and the
permanent stays bounded away from zero as $n$ grows. They also proved
$\Pr[\per(M)=0]\leq 1/q+O(1/q^3)$ uniformly for $n\geq 3$.

Recently, Sun, Yang, and Zeng~\cite{SYZ} proved \cref{conj:GGK}, with
\[
  \Pr[\per(M)=0] \le \frac1q+O\big(\frac{\log n}{n}\big).
\]
uniformly over odd prime powers $q$.

\subsection{Our approach}

As \cref{eq:the-alpha-equality} indicates, what we ultimately need to show is that the probability that every $(n-1)\times (n-1)$ submatrix of a random $n\times (n-1)$ matrix has zero permanent is exponentially small in $n$. We write $\alpha(n)$ for this probability. In the end, we arrive at a recurrence that bounds $\alpha(n)$ from above by roughly $\frac{1}{q}(\alpha(n-1) + \alpha(n-2))$, up to an exponentially small additive term that only affects the constant $C$ in \cref{thm:main}. Once we have this recurrence, \cref{thm:main} follows easily.

A key identity in obtaining the recurrence is a connection between the distribution of the permanent and Gowers uniformity norms. Start with the product polynomial $\Pi_n(x)=x_1\cdots x_n$, and at each step replace the current polynomial $P(x)$ by the difference $P(x+h)-P(x)$. After $n$ steps, the result is independent of $x$ and equals the permanent of the matrix whose columns are the $n$ shifts. To see where Gowers norms enter, apply a fixed nontrivial additive character $\chi$ to the result after $k$ steps, turning it into a complex root of unity. The average over random $x$ and $k$ random shifts is by definition $\norm{\Pi_n}_{\U^k}^{2^k}$. At $k=n$, we are therefore averaging $\chi(\per(M))$ over a random matrix $M$, and this average is exactly $\alpha(n)$.

Therefore, the task of bounding $\alpha(n)$ reduces to bounding $\norm{\Pi_n}_{\U^n}^{2^n}$, which is not immediately any easier. We show that $\norm{\Pi_n}_{\U^n}^{2^n}$ can itself be expressed as an average of the $2^k$th powers of the $\U^k$ norms of degree-$k$ multilinear polynomials. The case $k=2$ is particularly useful. To see why, fix the first column of $M$. Except with exponentially small probability, it has at least three nonzero entries, and we show that keeping just three can only increase the average of $\chi(\per(M))$ over the remaining columns. The three minors in the expansion along this column share $n-3$ rows. Once we fix those rows, each minor depends on a different pair of the three remaining rows. We show that the resulting average is bounded by the \emph{sixth power} of the $\U^2$ norm of a single quadratic polynomial. This is where we gain a factor in the recurrence. The fourth power of that same norm already averages to $\alpha(n-1)$, and whenever the quadratic is nonzero, its rank is at least two, so the extra two powers save a factor of $1/q$. It remains to bound the probability that the quadratic vanishes. Its coefficients are themselves permanental minors, and comparing minors of consecutive orders gives the term involving $\alpha(n-2)$.

\paragraph{Statement on AI Use.} We started working on this problem before generative AIs had become such prominent tools. Our approach was indeed to compute the Gowers norm of the product polynomial $\Pi(x_1, \dots, x_n)$. We used ChatGPT and Claude to prove the core claims using our supplied methodology. The paper itself is written by the authors. We also used generative AIs to assist with copyediting and typesetting.

\section{Preliminaries}

We introduce some notation and definitions, and recall some basic facts about the permanent which we use throughout the paper.

We use $[n]=\{1,\ldots,n\}$. The field $\F_q$ is fixed throughout the paper, where $q = p^\ell$ for some odd prime $p$ and integer $\ell\ge 1$. All random matrices and vectors are uniform and their entries come from $\F_q$, unless we specify otherwise. We use $\M_{n\times m}$ for the set of $n\times m$ matrices over $\F_q$. We regard vectors as columns. Given a matrix $M$, its submatrix restricted to the rows indexed by $S$ and the columns indexed by $T$ is denoted by $M_{S,T}$. We write $M_S$ if only the rows are restricted and $M_{*,T}$ if only the columns are. We use $-S$ (or $-T$) to remove the specified rows (or columns) from $M$.

\begin{fact}\label{fact:per-is-uniform-if-not-zero}
Let $M\sim \M_{n\times n}$. For all $a,b \in \F_q \setminus \{0\}$, the two events $\per(M) = a$ and $\per(M) = b$ are equiprobable.
\end{fact}

The key notion in this work is the \emph{permanental rank} of a matrix defined below. It was first introduced by \cite{Yu99} in connection with the Alon-Jaeger-Tarsi conjecture~\cite{AT89}.

\begin{definition}[Permanental rank]
   Given a matrix $W\in \M_{n\times m}$, its \emph{permanental rank} denoted by $\perk(W)$ is the maximum $r$ for which $W$ has an $r\times r$ submatrix whose permanent is nonzero. If $\perk(W) = \min\{n, m\}$, then we say $W$ has \emph{full perk}.
\end{definition}

The permanent of a square submatrix is called a \emph{permanental minor}. If all $r\times r$ permanental minors of a matrix vanish, then so do all its $(r+1)\times(r+1)$ permanental minors. We adopt the convention that the permanent of an empty matrix is $1$.

Write $\beta(n,m)$ for the probability that a uniformly random $n\times m$ matrix does not have full perk. That is,
\[
  \beta(n,m)=\Pr_{W\sim\M_{n\times m}}[\perk(W)<\min\{n,m\}].
\]
We single out the case of one more row than column by writing $\alpha(n)=\beta(n,n-1)$ for $n\geq1$.

The value of $\alpha(n)$ determines the distribution of the permanent \cite{GGK} and the reason is as follows. Let $M = [a_{ij}]$ be a uniformly random $n\times n$ matrix. Then $\per(M) = \sum_{j=1}^n a_{1j} \per(M_{-1,-j})$. If all $\per(M_{-1,-j})$ are zero, then $\per(M)$ is clearly zero too. Otherwise, conditioned on the event that $M_{-1}$ has full perk, $\per(M)$ is a nonzero linear form in the uniform first row and is therefore uniform on $\F_q$. It follows that
\begin{equation}\label{eq:law}
\Pr[\per(M) = 0] = \beta(n, n) = \frac{1}{q} + \left(1-\frac{1}{q}\right)\alpha(n).
\end{equation}

Since all nonzero values are equiprobable, \cref{eq:law} gives, for all $a \neq 0$, $\Pr[\per(M) = a] =\frac{1-\alpha(n)}q$.

\section{Proof of the exponential equidistribution of the permanent}\label{sec:quadratic}

The key step in the proof of \cref{thm:main} is the following lemma.

\begin{lemma}\label{lem:main}
    Let $n \ge 3$. Then,
    \begin{equation}\label{eq:main}
    \alpha(n) \le n^2q^{-n+2} + c_1\,\alpha(n-1) + c_2\,\alpha(n-2),
    \end{equation}
    where $c_1 = 1/q$ and $c_2 = (1 - 1/q)(1/q+1/q^3)$. Note that $c_1 + c_2 < 1$.

    For $n=1,2,3$ we have $\alpha(1) = 0$, $\alpha(2) = q^{-2}$ and $\alpha(3)\le2q^{-2}$.
\end{lemma}

\begin{proof}[Proof of \cref{thm:main} using \cref{lem:main}]
By \cref{eq:law}, it suffices to bound $\alpha(n)$. Let $r = 1/\sqrt q+1/(2q)$ and divide each side of the recurrence in \cref{lem:main} by $r^n$ to obtain,
\begin{align*}
  \frac{\alpha(n)}{r^n}
  &\le
  \frac{n^2q^{-n + 2}}{r^n} +  c_1\frac{\alpha(n-1)}{r^{n}} + c_2\frac{\alpha(n-2)}{r^{n}},
\end{align*}
  A routine computation shows that $c_1/r + c_2/r^2 \leq 1$ and $n^2q^{-n + 2}/r^n \le n^2q^{-n/2 + 2}$. Therefore,
\begin{align*}
  \frac{\alpha(n)}{r^n} &\le n^2q^{-n/2 + 2} + \max\left\{\frac{\alpha(n-1)}{r^{n-1}}, \frac{\alpha(n-2)}{r^{n-2}}\right\}
\end{align*}

For small values of $n$ note that $\alpha(1)/r, \alpha(2)/r^2, \alpha(3)/r^3 \le 2$. Therefore, by iterating the above recurrence we obtain the bound $\alpha(n)\leq Cr^n$ for every $n\geq1$, with the absolute constant
\[
  C = 2+\sum_{k=4}^{\infty} k^2 3^{-k/2 + 2}<\infty,
\]
since $q^{2-k/2}\leq 3^{2-k/2}$. This gives $\Pr[\per(M) = 0] \le 1/q + C r^n$ as required.
\end{proof}

To complete the proof the \cref{thm:main}, it remains to prove \cref{lem:main}. We break the proof into two steps, each formulated as a lemma which we prove in \cref{sec:product,sec:beta-alpha} respectively.
\begin{lemma}\label{lem:quadratic-ranks}
For $n\geq3$,
\[
  \alpha(n)\leq n^2q^{-n+2} + \frac{1}{q}\,\alpha(n-1)+(1-\frac{1}{q})\,\beta(n-1,n-3).
\]
\end{lemma}

\begin{lemma}\label{lem:beta-to-alpha}
For $n\geq 3$,
\[
  \beta(n-1,n-3) \leq (\frac{1}{q}+\frac{1}{q^3})\,\alpha(n-2).
\]
\end{lemma}

\begin{proof}[Proof of \cref{lem:main} using \cref{lem:quadratic-ranks,lem:beta-to-alpha}]
    It is evident that for $n\ge 3$ \cref{lem:quadratic-ranks,lem:beta-to-alpha} together imply \cref{eq:main}.
    The value of $\alpha(1) = 0$ by definition, and $\alpha(2) = 1/q^2$ is trivial. To bound $\alpha(3)$ consider a random $2\times 3$ matrix $\big(\begin{smallmatrix}a & x & z \\b & y & w\end{smallmatrix}\big)$. The first column vanishes with probability $1/q^2$. Otherwise, conditioned on the first column not vanishing, we have $\per\big(\begin{smallmatrix}a & x\\ b & y\end{smallmatrix}\big) = \per\big(\begin{smallmatrix}a & z\\ b & w\end{smallmatrix}\big) = 0$ with probability $1/q^2$. This bounds $\alpha(3) \le q^{-2} + (1-q^{-2})q^{-2} \le 2q^{-2}$.
\end{proof}

\begin{remark}
    We note that \cref{lem:quadratic-ranks} alone suffices to prove exponentially small bound in \cref{thm:main}. However, by combining it with \cref{lem:beta-to-alpha}, we obtain a recursive formula only in terms of $\alpha(n)$ as in \cref{lem:main}, which we believe is more intuitive.
\end{remark}
\section{Gowers norms and the distribution of the permanent}\label{sec:product}

The goal in this section is to prove \cref{lem:quadratic-ranks}.

\subsection{The profile polynomial}

Our approach is to bound the Gowers norm of a certain multilinear polynomial. To bridge the gap between the permanent and Gowers norm, we encode the \emph{permanental profile} $(\per(W_S) : S\subseteq [n], \card{S} = n-k)$ of a given matrix $W\in \M_{n\times (n-k)}$ into a multilinear polynomial. With $x^T \defeq \prod_{i\in T}x_i$ let
\[
\Phi_W(x_1,\dots,x_n) = \sum_{\substack{T \seq [n]\\ \card{T} = k}} \per(W_{-T})\, x^T.
\]

Note that for a square matrix $M \in \M_{n\times n}$ we have $\Phi_M(x) = \per(M)$.

Given an $n$-variate polynomial $P\colon \F_q^n\to \F_q$, its discrete derivative in direction $h\in \F_q^n$ is the polynomial $\dder_hP(x) = P(x+h) - P(x)$, which necessarily has a smaller degree than $P$. Let $H\in \M_{n\times k}$ denote the matrix whose columns are $h_1,\dots,h_k$, and write $\dder_H P$ as a shorthand for the repeated derivative $\dder_{h_1}\dots \dder_{h_k}$. We have the following key identity.

\begin{lemma}\label{eq:ryser}
Let $\Pi_n(x_1,\dots,x_n) = x_1\cdots x_n$ be the product polynomial and let $W\in \M_{n\times (n-k)}$. Then, 
\[
\dder_W \Pi_n(x) = \Phi_W(x) + R_W(x),
\]
for some polynomial $R_W(x)$ with $\deg(R_W) < k$. In particular, for a square matrix $M \in \M_{n\times n}$ we have $\dder_M \Pi_n(x) = \per(M)$.
\end{lemma}
\begin{proof}
    Let $W = [w_{ij}]$ and let $w_{*j}$ denote its $j$-th column. Unrolling the definition of $\dder_W$ we have
    \begin{align*}
        \dder_W \Pi_n(x) &= \sum_{S\subseteq[n-k]}(-1)^{n-k-\card{S}}\,\Pi_n \Big(x+\sum_{j\in S}w_{*j}\Big)\\
        &= \sum_{S\subseteq[n-k]}(-1)^{n-k-\card{S}}\prod_{i=1}^n\Big(x_i + \sum_{j\in S} w_{ij}\Big).
    \end{align*}
    Since each derivative lowers the degree, $\deg(\dder_W \Pi_n) \le k$, so it is enough to show that for every $T \seq [n]$ with $\card{T} = k$ the coefficient of $x^T$ is $\per(W_{-T})$. We take $T = \{1, \dots, k\}$; any other $T$ is handled the same way after relabeling the rows.

    In the product $\prod_{i=1}^n\big(x_i + \sum_{j\in S} w_{ij}\big)$, the terms producing $x^T$ are exactly
    \[
    x_1x_2\cdots x_k\, w_{(k+1)j_1}\cdots w_{nj_{n-k}}, \qquad j_1,\dots,j_{n-k}\in S.
    \]
    Fix a tuple $(j_1,\dots,j_{n-k}) \in [n-k]^{n-k}$ and let $J = \{j_1,\dots,j_{n-k}\}$. This term appears in the product for $S$ if and only if $S \supseteq J$, so its total coefficient in $\dder_W\Pi_n$ is
    \[
    w_{(k+1)j_1}\cdots w_{nj_{n-k}} \sum_{S \supseteq J} (-1)^{n-k-\card{S}}.
    \]
    If there is a repetition among $j_1,\dots,j_{n-k}$, then $J \neq [n-k]$, the sum vanishes and the term cancels out. Otherwise, $J = [n-k]$, only $S = [n-k]$ contributes, and it does so with sign $+1$. The tuples with distinct entries are exactly the permutations $\sigma$ of $[n-k]$, so the coefficient of $x^T$ is
    \[
    \sum_{\sigma}\prod_{i=1}^{n-k} w_{(k+i)\sigma(i)} = \per(W_{-T}).
    \]
    Finally, for a square matrix $M$ we have $k = 0$, so $R_M = 0$ and $\dder_M\Pi_n(x) = \Phi_M(x) = \per(M)$.
\end{proof}

Given the rectangular matrix $W\in \M_{n\times (n-k)}$, we may complete it to a square matrix by appending $k$ columns of variables $y_1,\dots, y_k$. The permanent of this square matrix is a symmetric multilinear form in the variables $y_i$, and we use the notation $T_W(y_1,\dots, y_k) = \per(W \mid y_1 \mid \dots \mid y_k)$.
\begin{corollary}[of \cref{eq:ryser}]\label{cor:TW}
$T_W(y_1,\dots, y_k) = \dder_{y_1}\dots \dder_{y_k} \Phi_W(x)$.
\end{corollary}
\begin{proof}
By \cref{eq:ryser}, $\dder_W\Pi_n=\Phi_W+R_W$ with $\deg R_W<k$.
Taking $k$ derivatives makes $R_W$ vanish identically as its degree is smaller than $k$. Thus, writing
$M=[W\mid y_1\mid\cdots\mid y_k]$, we have
\[
  \dder_{y_1}\cdots\dder_{y_k}\Phi_W(x)
  = \dder_{y_1}\cdots\dder_{y_k}\dder_W\Pi_n(x)
  = \dder_M\Pi_n(x)
  = \per(M),
\]
where the last equality is the square-matrix case of \cref{eq:ryser}.
\end{proof}

To summarize \cref{eq:ryser} and \cref{cor:TW}, taking derivatives of the product polynomial $\Pi_n$ gives rise to $\Phi_W$, and taking $k$ further derivatives gives the multilinear form $T_W$.

\begin{remark}
The square-matrix case of \cref{eq:ryser} implies that for an $n\times n$ matrix $M = [a_{ij}]$ we have $\per(M) = \sum_{S\subseteq[n]}(-1)^{n-\card{S}}\prod_{i=1}^n \big(x_i+\sum_{j\in S}a_{ij}\big)$. This is known as the \emph{Ryser's formula} for the permanent \cite{Ryser}. The fact that $n$ derivatives of $\Pi_n$ gives the permanent of the matrix of derivative directions is not by itself new. Indeed, traces of this connection can be found in several works relating to higher-order Fourier analysis \cite{Sam07,LMS11, BKSSZ09}. We use the more general statement \cref{eq:ryser} to pass from $\U^n$ to $\U^2$. We are implicitly using the bias--rank relation for quadratic polynomials \cite{GT,TZ, KL08}.
\end{remark}

\subsection{Gowers norm of $\Phi_W$ and the distribution of the permanent}

The \emph{polynomial phase} of $P\colon \F_q^n\to\F_q$ is the function $\chi(P)\colon \F_q^n\to\C$ where $\chi$ is a fixed nontrivial additive character of $\F_q$.\footnote{For a prime field $\F_p$, one can take $\chi(x) = e^{2\pi i x/p}$, and for the field $\F_q$, one can take $\chi(x) = e^{2\pi i \Tr(x)/p}$, where $\Tr$ is the trace.} The Gowers $\U^k$ norm of $P$ is the following quantity.
\[
\norm{P}_{\U^k} \defeq \Big(\E_{x,h_1,\dots,h_k} \chi(\dder_{h_1}\dots \dder_{h_k}P(x))\Big)^{1/2^k} = \Big(\E_{x,h_1,\dots,h_k} \chi\big(\sum_{S\seq[k]} (-1)^{k - \card{S}} P\big(x + \sum_{i \in S}h_i\big)\big)\Big)^{1/2^k}.
\]

Gowers $\U^k$ norm takes the average value after $k$ derivatives in random directions. Therefore, \cref{eq:ryser} gives the following corollary.

\begin{lemma}\label{lem:alpha-in-terms-of-Uk}
    Fix any $k\in [n]$. For a random matrix $W \sim \M_{n\times (n-k)}$,
    \[
    \E_W\big(\norm{\Phi_W}_{\U^k}^{2^k}\big) = \alpha(n).
    \]
    In particular, $\norm{\Pi_n}_{\U^n}^{2^n} = \alpha(n)$.
\end{lemma}
\begin{proof}
    We have, 
    \begin{align*}
        \E_W\big(\norm{\Phi_W}_{\U^k}^{2^k}\big) = \E_W \E_{x,y_1,\dots, y_k \sim \F_q^n} \chi(\dder_{y_1} \dots\dder_{y_k}\Phi_W(x)).
    \end{align*}
    Let $M=[W\mid y_1\mid\dots\mid y_k]$. Its columns are independent and uniform, so $M$ is a uniform $n\times n$ matrix. By \cref{cor:TW}, $\dder_{y_1} \dots\dder_{y_k}\Phi_W(x) = \per(M)$, and hence
    \[
        \E_W\big(\norm{\Phi_W}_{\U^k}^{2^k}\big) = \E_M \chi(\per(M)). 
    \]
    By \cref{fact:per-is-uniform-if-not-zero}, the probability $1 - \Pr[\per(M) = 0]$ is split equally among the $q-1$ nonzero values. Moreover, $\sum_{a \in \F_q \setminus \{0\}}\chi(a) = -1$ since $\chi$ is nontrivial. Hence
    \begin{align*}
        \E_M\chi(\per(M)) &= \Pr[\per(M) = 0] + \big(1 - \Pr[\per(M) = 0]\big) \frac{1}{q-1}\sum_{a \in \F_q \setminus \{0\}}\chi(a)\\
        &= \frac{q\Pr[\per(M) = 0] - 1}{q-1} = \alpha(n),
    \end{align*}
    where the last equality uses $q\Pr[\per(M)=0] = 1 + (q-1)\alpha(n)$ from \cref{eq:law}.
\end{proof}

\subsection{Quadratic $\Phi_W$ and bounding $\alpha(n)$}

Define $H_n \colon \F_q^n\to [0,1]$ for $n\ge 2$ as follows. Let $B\sim \M_{n\times (n-1)}$ be uniformly random. Then,
\begin{equation}\label{eq:direction}
  H_n(u) \defeq \E_B \chi(\Phi_B(u)) = \E_B\chi\Big(\sum_{i=1}^n u_i\per(B_{-i})\Big).
\end{equation}

Note that indeed $H_n(u) \in [0,1]$ for all $u$. This is because for any fixing of the last $(n-2)$ columns of $B$ the summation $\sum_{i=1}^n u_i\per(B_{-i})$ becomes a linear function in the variables of $B$'s first column $B_{11}\dots B_{n1}$, and $\E_{(B_{11},\dots, B_{n1}) \sim \F_q^n}\chi(\ell(B_{11},\dots, B_{n1}))$ is either 0 or 1 for any linear function $\ell$.

Note that $\E_u H_n(u)=\alpha(n)$. We next show that setting a coordinate of $u$ to zero can only increase the value of $H_n$.

\begin{lemma}[Deleting a coordinate]\label[lemma]{lem:delete}
If $u'$ is obtained by setting one coordinate of $u$ to zero, then $H_n(u)\leq H_n(u')$.
\end{lemma}
\begin{proof}
Let $k\in [n]$ denote the coordinate that is set to zero in $u'$. Consider the value of $H_n(u)$ as in \cref{eq:direction}. To take the expectation over the random $B$ we sample rows of $B$ in the following order:
\begin{align*}
H_n(u) &= \E_{B_{-k}} \E_{B_k} \chi\Big(\sum_{i} u_i\per(B_{-i})\Big)\\
&= \E_{B_{-k}} \chi(u_k\per(B_{-k}))\E_{B_k} \chi\Big(\sum_{i \neq k} u_i\per(B_{-i})\Big)\\
\intertext{First, note that $\abs{\chi(u_k\per(B_{-k}))} = 1$. Second, $\E_{B_k} \chi\big(\sum_{i \neq k} u_i\per(B_{-i})\big)  \in \{0, 1\}$ since $\sum_{i \neq k} u_i\per(B_{-i})$ is a linear function of $B_k$; in particular, the inner expectation is nonnegative. By triangle inequality, it follows that}
&\le \E_{B} \chi\Big(\sum_{i \neq k} u_i\per(B_{-i})\Big) = H_n(u').\qedhere
\end{align*}
\end{proof}

\begin{lemma}[Three nonzero coordinates]\label[lemma]{lem:three}
Suppose $n\geq3$ and $u$ has at least three nonzero coordinates. For uniform $A\sim \M_{(n-1)\times(n-3)}$,
\begin{equation}\label{eq:three}
  H_n(u)\leq \E_A\big(\norm{\Phi_A}_{\U^2}^{6}\big)
  \leq \frac{1}{q}\alpha(n-1)+ \big(1-\frac{1}{q}\big)\beta(n-1,n-3).
\end{equation}
\end{lemma}

\begin{proof}
Since permuting $u$ does not affect the value of $H_n(u)$, we may assume that the first three coordinates of $u$ are nonzero. Let $a,b,c$ be their values, and let $u'=(a,b,c,0,\ldots,0)^\tp$. By \cref{lem:delete}, $H_n(u)\leq H_n(u')$. Our goal is to upper bound $H_n(u')$.

From the definition of $H_n$,
\begin{equation}\label{eq:in-terms-of-B}
  H_n(u')=\E_B\chi\bigl(
    a\per(B_{-1})+
    b\per(B_{-2})+
    c\per(B_{-3})\bigr),
\end{equation}
where $B_{-i}$ is obtained from $B$ by deleting row $i$. Write $B$ as $(x \mid y \mid z \mid A)^\tp$ where $x^\tp,y^\tp,z^\tp$ are the first three rows of $B$ and $A^\tp$ is the remaining.
\begin{center}
\begin{tikzpicture}[
  scale=0.60,
  dim/.style={-{Stealth[length=5pt]}, thin},
  dimlabel/.style={inner sep=2pt}
]
  \def\colgap{0.4}   

  \draw (0,0) rectangle (1,6);
  \draw (0,5) -- (1,5);
  \draw (0,4) -- (1,4);
  \draw (0,3) -- (1,3);

  \draw ({1+\colgap},0) rectangle ({6+\colgap},6);
  \draw ({1+\colgap},5) -- ({6+\colgap},5);
  \draw ({1+\colgap},4) -- ({6+\colgap},4);
  \draw ({1+\colgap},3) -- ({6+\colgap},3);

  \node at (0.5,6.45) {$u'$};

  \node at (0.5,5.5)  {$a$};
  \node at (0.5,4.5)  {$b$};
  \node at (0.5,3.5)  {$c$};
  \node at (0.5,2.55) {$0$};
  \node at (0.5,1.55) {$\vdots$};
  \node at (0.5,0.45) {$0$};

  \node at ({3.5+\colgap},5.5) {$x^{\tp}$};
  \node at ({3.5+\colgap},4.5) {$y^{\tp}$};
  \node at ({3.5+\colgap},3.5) {$z^{\tp}$};
  \node at ({3.5+\colgap},1.5) {$A^{\tp}$};

  \node[dimlabel] (Ltop) at ({3.5+\colgap},6.45) {$n-1$};
  \draw[dim] (Ltop) -- ({1+\colgap},6.45);
  \draw[dim] (Ltop) -- ({6+\colgap},6.45);
  \node[dimlabel] (Lright) at ({6.5+\colgap},3) {$n$};
  \draw[dim] (Lright) -- ({6.5+\colgap},6);
  \draw[dim] (Lright) -- ({6.5+\colgap},0);
  \node[dimlabel] (Lleft) at (-0.75,1.5) {$n-3$};
  \draw[dim] (Lleft) -- (-0.75,3);
  \draw[dim] (Lleft) -- (-0.75,0);
\end{tikzpicture}
\end{center}

Consider $\per(B_{-1})=\per[A\mid y\mid z]$. This is just $T_A(y, z)$. Therefore, \cref{eq:in-terms-of-B} can be rewritten as
\begin{equation}\label{eq:Hn-in-terms-of-TA}
  H_n(u')=\E_A\E_{x,y,z}
  \chi\bigl(aT_A(y,z)+bT_A(x,z)+cT_A(x,y)\bigr).
\end{equation}
By \cref{cor:TW}, its relation to the quadratic polynomial $\Phi_A$ is
\begin{equation}\label{eq:TA-vs-PhiA}
  T_A(v, w) = \dder_w\dder_v \Phi_A = \Phi_A(v+w) - \Phi_A(v) - \Phi_A(w).
\end{equation}
In particular, $T_A(w,w)=2\,\Phi_A(w)$. Let the linear space
\[
  K_A=\{w\in \F_q^{n-1}:T_A(v,w)=0\text{ for every }v\in \F_q^{n-1}\}.
\]

Let $r(A)=\codim K_A$ be the rank of the bilinear form $T_A$. Observe that $\Phi_A$ vanishes on $K_A$. Indeed, for every $w\in K_A$ we have $2\Phi_A(w)=T_A(w,w)=0$, and $q$ is odd. Write $\mu(A)=\Pr_{w\in \F_q^{n-1}}[w\in K_A]=q^{-r(A)}$. Taking expectation from the first equality in \cref{eq:TA-vs-PhiA} gives
\begin{equation}\label{eq:fourth}
  \norm{\Phi_A}_{\U^2}^4
  =\E_w\E_v\chi(T_A(v,w))
  =\mu(A).
\end{equation}

We now evaluate the $\E_{x,y,z}$ expectation in \cref{eq:Hn-in-terms-of-TA} for a fixed $A$. Average over $x$ first. The two terms involving $x$ sum to $T_A(x,bz+cy)$, so
\begin{align*}
  \E_{x,y,z}\chi\bigl(aT_A(y,z)+bT_A(x,z)+cT_A(x,y)\bigr) &= \E_{y,z}\chi\big(aT_A(y, z)\big) \E_x\chi\bigl(T_A(x,bz+cy)\bigr) \\
  &=\E_{y,z}\chi\bigl(aT_A(y,z)\bigr)\,\indicator{bz+cy\in K_A}.
\end{align*}
For each fixed $y$, the vector $bz+cy$ is uniform in $\F_q^{n-1}$ because $b\ne0$. Thus, $bz + cy \in K_A$ with probability $\mu(A)$. When $bz + cy \in K_A$ we have $0=T_A(y,bz+cy)=bT_A(y,z)+cT_A(y,y)$ which implies $aT_A(y,z)=-(2ac/b)\Phi_A(y)$. Therefore,
\[
  H_n(u')=\E_A\left[\mu(A)\,\E_y\chi\Big(\frac{-2ac}{b}\, \Phi_A(y)\Big)\right].
\]

To compute the magnitude of the inner expectation, take independent uniform $y,h\in \F_q^{n-1}$. The pair $(y,y+h)$ is also independent and uniform. Therefore
\[
  \abs[\Big]{\E_y\chi\Big(\frac{-2ac}{b}\, \Phi_A(y)\Big)}^2
  =\E_h\Big[\chi\Big(\frac{-2ac}{b}\, \Phi_A(h)\Big)
        \E_y\chi\Big(\frac{-2ac}{b}\, T_A(y,h)\Big)\Big]
  =\mu(A).
\]
The last equality holds because the inner expectation vanishes for $h\notin K_A$, while for $h\in K_A$ we have $\Phi_A(h)=0$. By the triangle inequality and \cref{eq:fourth},
\[
  H_n(u) \leq H_n(u') 
  \leq \E_A\big(\mu(A)^{3/2}\big)
  =\E_A\big(\norm{\Phi_A}_{\U^2}^{6}\big).
\]

It remains to bound $\E_A\big(\mu(A)^{3/2}\big)$. Observe that $T_A(e_i,e_i)=0$ for every $i$, and for distinct $i,j$, $T_A(e_i,e_j)$ is the permanent of the square submatrix of $A$ obtained by deleting rows $i,j$. If all these permanents vanish, then $T_A=0$ and $r(A)=0$. Otherwise, choose $i,j$ such that $T_A(e_i,e_j)\ne 0$. The two linear forms $T_A(e_i,\cdot)$ and $T_A(e_j,\cdot)$ are linearly independent, as can be seen by evaluating them at $e_i$ and $e_j$. Since both vanish on $K_A$, we have $r(A)=\codim K_A\geq 2$.

Thus, conditioned on $r(A) = 0$, we have $\mu(A)=1$, and $\mu(A)^{1/2}\leq q^{-1}$ otherwise. It follows that,
\[
  \E_A\big(\mu(A)^{3/2}\big)
  \leq q^{-1}\E_A\mu(A)
       +(1-q^{-1})\Pr_A[r(A)=0].
\]
The event $r(A)=0$ is exactly the event that all maximal permanental minors of $A$ vanish, whose probability is $\beta(n-1,n-3)$. Finally, combining \cref{eq:fourth} and \cref{lem:alpha-in-terms-of-Uk} we have $\E_A \mu(A) = \alpha(n - 1)$.
\end{proof}

\restate{lem:quadratic-ranks}

\begin{proof}[Proof of \cref{lem:quadratic-ranks}]
By \cref{eq:direction}, $\alpha(n)=\E_u H_n(u)$. The support of a direction with at most two nonzero coordinates is contained in some pair of coordinates. For each fixed pair, the probability that all coordinates outside the pair vanish is $q^{-n+2}$. By the union bound, the probability of such a direction is at most $\binom{n}{2}q^{-n+2}\leq n^2q^{-n+2}$. Use $H_n(u)\leq1$ on these directions and \cref{lem:three} on the others.
\end{proof}

\section{Bounding $\beta(n-1,n-3)$ in terms of $\alpha(n-2)$}\label{sec:beta-alpha}

Our goal in this section is to prove \cref{lem:beta-to-alpha}, which we restate here for convenience.

\restate{lem:beta-to-alpha}

This lemma also applies to the determinant and is not specific to the permanent if one replaces the definitions of $\alpha$ and $\beta$ to mean the usual notion of matrix rank instead of permanental rank.

In our way to prove \cref{lem:beta-to-alpha}, we first need the following claim.

\begin{lemma}\label{lem:consecutive}
Let $1\leq r\leq m$ and $s\geq r-1$. Let $M\sim \M_{s\times m}$. Then,
\[
\Pr\big[\perk(M) = r-1 \bigm| \perk(M) < r\big] \ge \prod_{j=m-r+2}^{m}(1-q^{-j}).
\]
\end{lemma}
\begin{proof}
We induct on $r$. For $r=1$ the order-zero minor is $1$ and the product is empty, giving $1\ge 1$.

Let $r\geq2$, and let $M_{-s}$ denote $M$ with its last row removed. First, we claim that
\begin{equation}\label{eq:shaving-row}
\Pr\big[\perk(M) = r-1 \bigm| \perk(M) < r\big] \ge \Pr\big[\perk(M) = r - 1 \bigm| \perk(M_{-s}) < r - 1\big].
\end{equation}

Now we justify the above inequality. The event $E = [\perk(M) < r]$ contains the event $E' = [\perk(M_{-s})<r-1]$ because adding a new row can increase the $\perk$ by at most one. Matrices $M$ that fall into their difference $E\setminus E'$ have exactly $\perk(M) = r - 1$. Thus conditioning on the larger event $E$ can only increase the probability that $\perk(M) = r - 1$.

It is enough to find a lower bound for the RHS of \cref{eq:shaving-row}. Conditioned on $\perk(M_{-s}) < r - 1$, the induction says the probability that $\perk(M_{-s}) = r - 2$ is at least $\prod_{j=m-r+3}^m (1 - q^{-j})$. Given an $(r-2)\times (r-2)$ submatrix of $M_{-s}$ with nonzero permanent, extend it to an $(r-1)\times (r-1)$ submatrix of $M$ by choosing an unused column and the last row of $M$. This submatrix of $M$ has permanent zero with probability $1/q$. We have $m - r + 2$ choices for the unused column and each permanent we get is independently zero with probability $1/q$. Therefore with probability at least $1 - q^{-m+r-2}$ at least one such minor is nonzero. Therefore,
\[
\Pr\big[\perk(M) = r - 1 \bigm| \perk(M_{-s}) < r - 1\big] \ge (1 - q^{-m+r-2})\cdot \prod_{j=m-r+3}^m(1 - q^{-j}) = \prod_{j=m-r+2}^{m}(1-q^{-j}). \qedhere
\]
\end{proof}

\begin{proof}[Proof of \cref{lem:beta-to-alpha}]
For $n=3$, both sides are zero since $\beta(2,0)=\alpha(1)=0$. Henceforth, assume $n\geq4$. Let $M\sim\M_{(n-1)\times(n-3)}$, and let $W$ denote $M$ with its last row removed. Since $\perk(M)<n-3$ implies $\perk(W)<n-3$, and $W$ is a uniform $(n-2)\times(n-3)$ matrix, we have
\[
  \beta(n-1,n-3)
  = \alpha(n-2)\Pr\big[\perk(M)<n-3 \bigm| \perk(W)<n-3\big].
\]

Apply \cref{lem:consecutive} to $W^\top$ with $s=r=n-3$, and $m=n-2$. Since transposition preserves permanental rank, this gives
\[
  \Pr\big[\perk(W)=n-4 \bigm| \perk(W)<n-3\big]
  \geq \prod_{j=3}^{n-2}(1-q^{-j}).
\]
Fix $W$ with $\perk(W)=n-4$. Choose a nonzero minor of order $n-4$ and extend it using the last row of $M$ and the unique unused column. After fixing the other entries of the last row, the extended permanent is an affine function of the remaining uniform entry, with the chosen nonzero minor as its coefficient. Thus the extension is nonzero with probability $1-q^{-1}$, in which case $\perk(M)=n-3$.

It follows that
\[
\begin{aligned}
  \Pr\big[\perk(M)<n-3 \bigm| \perk(W)<n-3\big]
  &\leq 1-(1-q^{-1})\prod_{j=3}^{n-2}(1-q^{-j})\\
  &\leq q^{-1}+(1-q^{-1})\sum_{j=3}^{\infty}q^{-j}
   = q^{-1}+q^{-3},
\end{aligned}
\]
where the second inequality uses
$1-\prod_{j=3}^{n-2}(1-q^{-j})\leq\sum_{j=3}^{n-2}q^{-j}$.
Multiplying by $\alpha(n-2)$ gives the desired bound.
\end{proof}

\bibliographystyle{alpha}
\bibliography{refs}

\end{document}